\documentclass[runningheads]{llncs}
\usepackage[T1]{fontenc}
\usepackage{newtxtext}
\usepackage[varvw]{newtxmath}
\usepackage{amsmath}
\usepackage{algorithmic}
\usepackage{graphicx}
\usepackage{textcomp}
\usepackage{xcolor}
\usepackage{array,tabularx}
\newcolumntype{Y}[1]{>{\hsize=#1\hsize\linewidth=\hsize\raggedright\arraybackslash}X}

\begin{document}

\title{Assessing the Robustness of Defense Frameworks Against Data Attacks on AI Systems\thanks{This paper has been accepted for presentation at the 3rd International Conference on Intelligent Digital Systems and Sustainable Technology (ICIDST 2026) following peer review.}}

\titlerunning{Defense Frameworks Against Data Attacks on AI Systems}
\author{Vishnu Kurnala
\and
Nelly Elsayed}
\authorrunning{V. Kurnala and N. Elsayed}
\institute{School of Information Technolgy, University of Cincinnati,
Cininnati OH 45221, USA\\
\email{kurnalvu@mail.uc.edu, elsayeny@ucmail.uc.edu}}

\maketitle

\begin{abstract}
Artificial intelligence systems are growing increasingly vulnerable to data-level threats, where even a handful of malicious entries can silently compromise an entire pipeline. Among the many possible attack surfaces, data poisoning stands out as the most fundamental, as it corrupts training data before any higher-level defense can take effect, quietly undermining model integrity at its source. A growing body of defense frameworks has emerged to address this. However, their effectiveness varies considerably by attack type, deployment context, and how well they scale under real-world conditions. This paper presents a structured literature review of 23 studies published between 2018 and 2026, examining how existing defense models hold up against data poisoning attacks across centralized, federated, and domain-specific AI settings. Drawing on a taxonomy that spans availability attacks, backdoor and trigger-based variants, clean-label attacks, and domain-specific poisoning, I comparatively assess defense mechanisms including data sanitization, anomaly detection, robust training, post-training repair, and certified defenses. The analysis consistently shows that no single defense holds up across all attack types and real-world conditions, with recurring gaps in scalability, resilience against adaptive adversaries, and the absence of standardized evaluation benchmarks. These findings make one thing clear: data integrity is not merely one layer of AI security but a foundation upon which other security mechanisms depend.

\keywords{Data poisoning, adversarial machine learning, defense frameworks, training data integrity, backdoor attacks, artificial intelligence}
\end{abstract}

\section{Introduction}\label{sec:Introduction}
Artificial intelligence systems have become integral to critical domains, from healthcare to cybersecurity \cite{1,8}. This rapid integration has expanded the attack surface available to adversaries, with data-level threats emerging as a fundamental risk vector. Unlike model-level or system-level attacks that target the deployed systems, data poisoning attacks corrupt the training pipeline itself, injecting malicious behavior silently before any learned model is ever evaluated \cite{5,21}.

The gravity of data poisoning is amplified by its economy: empirical evidence suggests that as few as 10 to 15 malicious samples injected into a pool of millions of training records can manipulate model behavior or inject hidden backdoors that activate only under attacker-defined conditions \cite{3,11}. This asymmetry between attack cost and impact makes data poisoning a particularly significant threat. A 2025 meta-analysis found that corrupting just 0.001\% of LLM training tokens increases harmful outputs by 4.8\%, while poisoning 3\% of neural machine translation data achieves attack success rates between 12\% and 48\% \cite{3}.

Although defense literature includes areas such as data sanitization, anomaly detection, robust training, and certified defenses, these mechanisms vary widely in effectiveness, scalability, and resilience against adaptive adversaries \cite{14,23}. Critically, no single defense mechanism has demonstrated consistent performance across attack types and real-world deployment conditions \cite{1,19}. Moreover, the field lacks standardized validation benchmarks, making cross-study comparisons difficult \cite{3,19}.

This paper addresses the following research question: To what extent do existing defense models effectively detect, mitigate, and prevent data poisoning attacks to secure AI pipelines against data-level exploitation? To answer this question, we conducted a literature review of 23 papers published between 2018 and 2026, covering centralized deep learning, federated learning, and domain-specific AI contexts that include healthcare \cite{11}, smart grids \cite{15}, recommender systems \cite{17}, and code generators \cite{12}.

The remainder of this paper is organized as follows. Section~\ref{sec:background} provides the necessary background and defines the threat model. Section~\ref{sec:taxonomy} presents a taxonomy of data poisoning attacks, followed by a comparative analysis of defense frameworks in Section~\ref{sec:framework}. Section~\ref{sec:openChallenges} discusses the key open challenges and outlines promising directions for future research. Finally, Section~\ref{sec:conclusion} concludes the paper and summarizes its main findings.


\section{Review Method}\label{sec:Review Method}

The literature search was carried out using four major academic databases: IEEE Xplore, ACM Digital Library, arXiv, and Google Scholar. Keywords such as data poisoning attacks, adversarial machine learning, backdoor attacks, defense frameworks, and training data integrity were used to identify relevant studies. Papers published before 2016 were excluded to focus on recent developments and the current threat landscape. After screening the papers based on their titles and keyword relevance, 100 papers that directly discussed data poisoning, defense methods, or related data-level AI security issues were shortlisted.

The abstracts of these 100 papers were then reviewed over one week to determine their relevance to the study. During this stage, 77 papers were excluded because they focused mainly on inference-time adversarial attacks, model-level threats without a data-level component, or general AI security with limited discussion of poisoning defenses. The remaining 23 papers formed the final set and were selected based on their relevance to the research question, contribution to attack or defense frameworks, and coverage of different environments, including centralized deep learning, federated learning, and domain-specific AI systems.

\section{Background and Threat Model}\label{sec:background}

A machine learning pipeline typically consists of four main phases: data collection, model training, validation, and deployment. Data poisoning attacks target the training data used during the early stages of this pipeline, making their effects particularly difficult to detect and mitigate once the model has been trained \cite{5,21}. A model trained on poisoned data may perform normally on standard benchmarks while harboring latent vulnerabilities that an attacker can subsequently exploit \cite{13,18}.

The threat model for data poisoning can be characterized along three primary dimensions: the attacker's knowledge, capabilities, and objectives. First, based on the attacker's knowledge of the target system, threat actors can be categorized as full-knowledge, partial-knowledge, or limited-knowledge attackers \cite{14,23}. Full-knowledge attackers are assumed to possess extensive information about the target system, such as its architecture, parameters, training procedure, or training data, and are commonly considered in worst-case analyses to establish theoretical bounds on attack effectiveness \cite{15}. Partial-knowledge attackers possess only a subset of this information and may therefore represent more realistic threat scenarios in practical machine learning deployments \cite{17}. Limited-knowledge attackers have minimal internal knowledge of the target model and may instead rely on externally observable information, such as model predictions or query responses.

Second, the attacker's capabilities determine the available attack surface. Threat actors may compromise the data collection pipeline by injecting malicious samples into web-scraped datasets, such as those derived from Common Crawl or public code repositories \cite{3,12}. In federated learning environments, malicious participants may submit poisoned local updates or manipulated gradients to influence the global model \cite{19,22}. Attackers may also exploit the AI supply chain by compromising pretrained or foundation models before their downstream deployment \cite{11}.

Third, data poisoning attacks can be distinguished according to the attacker's objective. Availability attacks aim to degrade overall model performance, thereby reducing the reliability or usability of the target system. Integrity attacks seek to manipulate model behavior for selected inputs or classes while preserving performance on benign data to reduce the likelihood of detection. Backdoor attacks introduce hidden behaviors into the model such that inputs containing an attacker-defined trigger produce a targeted malicious response while the model otherwise maintains apparently normal behavior \cite{16,20}.

A foundational principle underlying data poisoning research is that the security and reliability of AI systems depend substantially on the integrity of the data used to train them. Model- and system-level defenses may provide limited protection when adversarial manipulation of the training data remains undetected \cite{1,5}. Data poisoning therefore represents a fundamental threat to the trustworthiness of machine learning systems and motivates the need for defense mechanisms that protect data integrity throughout the AI lifecycle.

\section{Taxonomy of Data Poisoning Attacks}\label{sec:taxonomy}
\subsection{Availability, Integrity, and Backdoor Attacks}
The primary classification of data poisoning attacks is based on the objective of the attacker. To maximize the classification loss across the complete model, attackers perform availability attacks, causing general performance degradation \cite{16,20}. Highly efficient attack models include gradient-based ascent attacks and GAN-based availability attacks, which have high accuracy degradation and minimal poisoning budgets. This is possible because the GAN-based methods generate synthetic poisoned samples that are statistically indistinguishable from clean data \cite{14,20}.

Integrity attacks target the misclassification of specific inputs while maintaining the overall accuracy of the model to avoid detection \cite{21}. The DeepPoison attack, through feature-based manipulation, achieves a 91\% accuracy drop on targeted classes using only 7\% poisoned samples \cite{14}. Bilevel optimization attacks \cite{24}, such as MetaPoison and Witches' Brew, formulate poisoning as a nested optimization problem, crafting minimal malicious data to manipulate machine learning models while considering how regularizers and hyperparameters adapt. These optimization attacks have achieved greater than 90\% targeted success on ResNet architectures \cite{16,21}.

Backdoor attacks represent the most operationally dangerous variant, implanting a trigger-activated vulnerability that persists through standard training and evaluation \cite{13,18}. BadNets, a backdoor attack introduced by Gu et al.~\cite{18}, has shown a near-100\% attack success while maintaining accuracy, exposing a basic vulnerability in the training paradigm. The FLIP attack achieves a near-perfect backdoor installation using only 2\% label corruption on CIFAR-10 without any feature modification \cite{16}.

\subsection{Clean-Label and Trigger-Based Variants}

Clean-label attacks represent an advanced and stealthy attack category in which the attacker does not modify sample labels; rather, they apply subtle, difficult-to-detect perturbations to training inputs during the training phase \cite{5,21}. The Poison Frog and Feature Collision attacks achieve this by devising adversarial perturbations that move poisoned samples into feature-space proximity to a target class \cite{21}. Convex Polytope and Bullseye Polytope attacks achieve greater than 90\% targeted success on ResNet classifiers while being visually indistinguishable from clean samples \cite{16,21}.

Trigger-based backdoor variants have evolved significantly in complexity. Visible trigger attacks (BadNets and Blended Injection) inject detectable patch patterns but remain effective against basic defenses \cite{5,18}. Stealthy trigger variants remove visible artifacts entirely: WaNet employs smooth image warping, Hidden Killer operates in the frequency domain, and ISSBA generates sample-specific invisible triggers, all of which successfully bypass Neural Cleanse and Spectral Signature detection \cite{13,18}.

\subsection{Domain-Specific Variants}
Federated learning environments introduce unique poisoning dynamics, as the central server cannot inspect clients' raw data, and privacy-preserving protocols further obscure individual contributions \cite{19,22}. Distributed Backdoor Attacks (DBA) exploit this issue by distributing partial trigger patterns across multiple colluding clients that appear to be benign, but whose combined effect activates a backdoor in the global model \cite{22}. Scaling attacks amplify the poisoned gradient magnitude while preserving its direction, bypassing distance-based aggregation defenses such as Krum \cite{blanchard2017machine,19}.

In healthcare AI, Abtahi et al. \cite{11} demonstrated that attack success is independent of dataset proportion. It was shown that 100 to 500 poisoned samples can compromise models serving millions of patients, with detection delays lasting 6 to 12 months due to HIPAA and GDPR constraints. Smart grid adversaries exploit time-series regression vulnerabilities through Replay-based Sample Labeling and Fast Gradient Adversarial Variant attacks \cite{15}. Recommender systems are prone to grey-box poisoning from GAN-generated fake profiles that attain high attack success while evading statistical detection \cite{17}. AI code generators exhibit attack success rates of up to 80\% without any degradation in code correctness, with only 6\% of the training code being replaced by security-vulnerable versions \cite{12}.

\section{Defense Frameworks: Comparative Analysis}\label{sec:framework}

\subsection{Data Sanitization and Preprocessing Defenses}
The goal of data sanitization defenses is to identify and eliminate poisoned samples before model training. One well-known method, Activation Clustering \cite{chen2018detecting,5,22}, operates by extracting internal model representations for each training sample, clustering them by class, and identifying anomalous clusters associated with malicious inputs. This method may be effective against visible trigger-based backdoors but fails against clean-label attacks and distributed backdoors, where samples do not form separable clusters \cite{16}.

SEVER \cite{diakonikolas2019sever,21} uses influence functions to identify training samples with a disproportionate impact on test loss, offering a mathematical alternative to cluster-based detection. However, influence estimation is computationally expensive and introduces substantial overhead for large deep networks, limiting its practical scalability \cite{5,21}. The ANTIDOTE framework implements statistical outlier detection that removes anomalous samples just before training by embedding a robust Principal Component Analysis (PCA) algorithm into the model estimation process. This approach is largely effective against label-flipping attacks but can be bypassed by feature-based clean-label attacks, which are designed to mask malicious data as statistical inliers \cite{14}.

Thomas et al.~\cite{6} developed a preprocessing pipeline combining denoising autoencoders, MinMax scaling, SMOTE oversampling, and PCA dimensionality reduction, improving model resilience against generative AI poisoning. Aladag et al. \cite{2} proposed an AutoEncoder defense trained exclusively on clean data that flags manipulated samples via reconstruction. This approach achieved 60\% detection without any labeled data, but the 40\% miss rate and low scalability highlight fundamental constraints of reconstruction-based approaches.

\begin{table}[!t]
	\centering
	\caption{Comparative Analysis of Defense Frameworks}
	\label{tab}
	\footnotesize
	\setlength{\tabcolsep}{2.5pt}
	\renewcommand{\arraystretch}{1.15}
	
	\begin{tabularx}{\linewidth}{|Y{1.05}|Y{0.90}|Y{1.05}|Y{0.75}|Y{1.45}|Y{0.80}|}
		\hline
		
		\textbf{Defense Mechanism} &
		\textbf{Attack Type} &
		\textbf{Defense Performance} &
		\textbf{Comp. Cost} &
		\textbf{Key Limitation} &
		\textbf{Refs.} \\ \hline
		
		Neural Cleanse &
		Backdoor / Trigger &
		High (validated) &
		Low--Medium &
		Fails against some invisible or adaptive triggers &
		\cite{5,13,16,18,20} \\ \hline
		
		Activation Clustering &
		Backdoor / Trigger &
		Moderate--High &
		Medium &
		Limited against clean-label \& diffuse attacks &
		\cite{5,12,16,20,21,22} \\ \hline
		
		STRIP &
		Backdoor (inference) &
		95\% detection &
		Low &
		Stealthy/blended attacks may bypass detection &
		\cite{5,13,16,18} \\ \hline
		
		Fine-Pruning &
		Backdoor removal &
		High (post-training) &
		Medium &
		May degrade clean accuracy &
		\cite{5,13,18} \\ \hline
		
		Adversarial Training &
		General poisoning &
		Moderate &
		High &
		Limited generalization to novel attacks &
		\cite{1,3,7,8,9,14,21} \\ \hline
		
		Randomized Smoothing &
		Certified defense &
		Provable robustness ($L_2$) &
		Very High &
		10--20\% accuracy loss &
		\cite{5,16,20,21} \\ \hline
		
		Krum / Multi-Krum &
		FL Byzantine &
		Moderate &
		Medium &
		Depends on assumptions about Byzantine clients &
		\cite{19,22} \\ \hline
		
		FLTrust &
		FL Byzantine &
		High &
		Medium &
		Requires clean root data at the server &
		\cite{19,22} \\ \hline
		
		SEVER &
		General poisoning &
		High &
		Very High &
		Computationally expensive for deep networks &
		\cite{5,21} \\ \hline
		
		De-Pois (GAN-based) &
		Attack-agnostic &
		High ($>0.9$ F1) &
		High &
		Complex dual-GAN deployment &
		\cite{14} \\ \hline
		
		Knowledge Graph Verification &
		LLM poisoning &
		$>90\%$ capture &
		Domain-specific &
		Limited to the biomedical domain &
		\cite{3} \\ \hline
		
		AEAD-TL &
		Adaptive / stealthy &
		96.2\% accuracy (CIFAR-10) &
		High &
		Complex setup and initial cost &
		\cite{4} \\ \hline
		
		MEDLEY (Healthcare) &
		Multi-domain &
		High (analytical) &
		High &
		Requires clinical validation &
		\cite{11} \\ \hline
		
		AutoEncoder Defense &
		Label-flipping &
		60\% detection &
		Low &
		40\% miss rate; evaluated on a small dataset &
		\cite{2} \\ \hline
		
		XGBoost (Wearable) &
		Label-flipping (IoT) &
		93\% detection &
		Low--Medium &
		Requires a large labeled dataset &
		\cite{10} \\ \hline
		
	\end{tabularx}
\end{table}

\subsection{Detection During Training}
Training-phase detection mechanisms observe the learning process to identify anomalous patterns associated with poisoning. Spectral Signature analysis \cite{tran2018spectral,5,21} identifies poisoned elements in learned feature representations by analyzing the spectral decomposition of the activation matrix. While broadly applicable across attack types, it produces false positives and degrades at very low poisoning rates, where spectral traces are insufficient for reliable separation.

Hatwar et al. \cite{4} proposed five detection architectures to overcome the limitations of static anomaly detection. AEAD-TL (Adaptive Ensemble with Transfer Learning) achieves 0.962 detection accuracy with a 0.018 false positive rate on CIFAR-10 under a 10\% label-flipping attack. This represents a 5-percentage-point improvement over existing state-of-the-art baselines. This is achieved by combining ensemble aggregation with gradient-descent transfer learning that adapts to evolving attack patterns without full retraining. GARNN (Graph Attack Resistant Neural Networks) extends detection to graph-structured data by monitoring node distances, outperforming all existing industry-standard baselines on the CORA dataset under 20\% edge poisoning \cite{4}.

For federated learning, FL-DPD compares client gradient deviations against a threshold, down-weighting suspicious updates before global aggregation \cite{4}. FLARE assigns trust scores based on distances between penultimate-layer representations, assuming that the majority of clients are benign. While this assumption is reasonable in many practical settings, the defense may become less effective when multiple malicious clients coordinate their updates, potentially undermining the representation-based mechanism used to distinguish benign from malicious participants \cite{22}.

\subsection{Post-Training and Inference-Time Defenses}
Post-training defenses operate after model training is complete, removing embedded backdoors or detecting triggered inputs at inference time. Neural Cleanse \cite{5,18} reconstructs the minimal adversarial input that causes universal misclassification across inputs, identifying it as the backdoor trigger. It has been validated across studies as a widely adopted backdoor defense baseline but fails against dynamic, invisible, and smooth-warping triggers such as WaNet and ISSBA, which do not produce minimal universal noise \cite{13}.

Fine-Pruning \cite{liu2018fine,5,18} detects and removes inactive neurons that normally remain unused on clean data but become active when a backdoor trigger appears, and then fine-tunes the model using a small clean dataset to recover its performance. This combined method works better than using either pruning or fine-tuning alone, but it may reduce clean-data accuracy when the fine-tuning dataset is too small and may not completely remove advanced backdoors \cite{13,18}. NAD (Neural Attention Distillation) \cite{13}, on the other hand, uses a clean teacher model to transfer normal behavior to an infected student model, helping repair it without full retraining while maintaining clean accuracy. However, NAD strongly depends on the teacher model being trustworthy because a compromised teacher can reduce the effectiveness of the defense.

STRong Intentional Perturbation (STRIP)~\cite{5,13} detects backdoored inputs during model use by intentionally combining the input with other images and examining how much the model's prediction changes. Normal inputs usually produce different predictions, resulting in higher entropy, while poisoned inputs continue to produce similar predictions because the backdoor trigger controls the model's output, resulting in low entropy. STRIP can achieve more than 95\% detection accuracy with a false positive rate of less than 5\% for visible triggers, making it suitable for real-time use because it does not require model retraining. However, its effectiveness decreases against hidden or low-visibility triggers that are difficult to detect \cite{13,18}.

\subsection{Federated and Generative AI-Specific Defenses}
Byzantine-robust aggregation replaces standard FedAvg averaging with methods that are more resistant to malicious or abnormal client updates. Krum \cite{19,22} selects the client update with the smallest overall distance from its nearest neighboring updates, providing mathematical protection against Byzantine clients under assumptions regarding the number of malicious participants. However, its robustness decreases as the proportion of compromised clients increases, particularly when the assumptions required for Byzantine tolerance are violated. It can also be vulnerable to carefully crafted attacks designed to manipulate model updates while remaining consistent with the aggregation criterion \cite{19}. Trimmed Mean and coordinate-wise Median remove extreme values before aggregation, allowing them to tolerate higher rates of compromised clients under their respective robustness assumptions. However, they can still be vulnerable to carefully designed adaptive attacks \cite{19,22}.

FLTrust \cite{cao2020fltrust,19,22} uses cosine similarity to measure how closely each client update aligns with a trusted server update. Updates with greater similarity receive higher weights during aggregation, making FLTrust more robust than several traditional aggregation methods. However, it requires a clean server-side root dataset, which can be difficult to obtain in environments with strict privacy requirements. BaFFle \cite{19,22} uses peer verification, in which model updates are evaluated by participating clients to identify potentially malicious behavior. Although this distributed validation strategy can strengthen backdoor detection without relying exclusively on the central server, its effectiveness depends on the reliability of the participating clients and may be challenged when multiple clients are compromised. CRFL \cite{19,22} provides certified robustness against federated learning backdoor attacks by introducing randomized model perturbation and controlling model parameters during the federated training process. However, its robustness guarantees depend on assumptions regarding the attack setting and poisoning strength.

For generative AI and LLM poisoning, knowledge graph-based verification \cite{3} has shown promising results by detecting more than 90\% of medically poisoned LLM outputs without using another LLM for verification. However, its dependence on domain-specific knowledge limits its applicability outside biomedical fields. Machine unlearning methods have also failed to completely remove the influence of poisoned data within practical computational limits \cite{3}. Similarly, Februus \cite{22} uses GAN-based input reconstruction to remove malicious trigger regions, but this approach can reduce accuracy on normal inputs and requires substantial computational resources.

\subsection{Cross-Framework Robustness Analysis}

The comparative analysis reveals that the robustness of a defense mechanism depends not only on its reported detection or mitigation performance but also on where it operates within the AI pipeline, the assumptions under which it is evaluated, and the attack strategies it is designed to address. As summarized in Table~\ref{tab}, defenses operate at different stages of the machine learning lifecycle and therefore provide different forms of protection. Data sanitization methods, such as Activation Clustering and SEVER, attempt to identify poisoned samples before their influence becomes embedded in the trained model \cite{5,21}. Training-time approaches instead monitor or modify the learning process, while post-training methods such as Neural Cleanse and Fine-Pruning attempt to identify or remove malicious behavior after it has already been incorporated into the model \cite{13,18}. Inference-time approaches such as STRIP provide an additional layer of protection by detecting suspicious inputs during model use rather than attempting to remove the underlying poisoning \cite{5,13}.

This distinction highlights an important tradeoff between early prevention and later-stage mitigation. Pre-training defenses can prevent malicious samples from influencing model parameters, but their effectiveness depends on poisoned data being distinguishable from legitimate training samples. This assumption becomes increasingly difficult to maintain for clean-label and stealthy attacks that are specifically designed to resemble benign data \cite{16,21}. Post-training and inference-time defenses avoid some of these preprocessing requirements but face a different limitation: malicious behavior may already be embedded within the learned representations. Consequently, these approaches may mitigate the observable effects of poisoning without necessarily guaranteeing that all traces of the attack have been removed.

The analysis also demonstrates that reported defense performance should not be interpreted independently of the assumptions and experimental conditions under which it was obtained. For example, federated learning defenses such as Krum and FLTrust rely on assumptions concerning malicious-client behavior or the availability of trusted server-side information \cite{19,22}. Similarly, reconstruction- and anomaly-based approaches depend on measurable differences between benign and poisoned samples, while certified defenses provide robustness guarantees only within formally defined threat and perturbation bounds \cite{5,16,20}. A defense can therefore demonstrate strong performance within its intended threat model while remaining vulnerable when an attacker operates outside those assumptions.

Another important distinction concerns the relationship between robustness and computational feasibility. Several defenses provide strong detection performance or formal guarantees at the cost of substantial computational overhead, while lightweight approaches may be easier to deploy but provide narrower protection. This tradeoff becomes particularly important as AI systems scale to large datasets, distributed learning environments, and foundation models. Similar tradeoffs have been observed in AI-based cybersecurity applications, where detection performance, computational efficiency, and model interpretability must be jointly considered to support reliable deployment under resource constraints \cite{Elsayed2026Explainability}. Robustness should therefore be evaluated not only in terms of attack detection or mitigation performance but also in terms of computational cost, deployment assumptions, adaptability to previously unseen attacks, and the ability to maintain clean-model performance.

Taken together, these findings suggest that defense robustness is better understood as a multi-dimensional property rather than a single performance measure. No defense examined in this review simultaneously provides broad attack coverage, low computational cost, minimal impact on clean accuracy, scalability, and resilience against adaptive adversaries. This observation supports a defense-in-depth approach in which complementary mechanisms are deployed across multiple stages of the AI lifecycle. Pre-training data validation, training-time anomaly detection, robust learning, post-training inspection, and inference-time monitoring can provide complementary layers of protection, reducing dependence on any single defense mechanism and limiting the opportunities available to adaptive attackers.

\section{Open Challenges and Future Research Directions}\label{sec:openChallenges}
\subsection{Adaptive Adversary Problem}

A major conclusion from the surveyed literature is that defenses based on a single mechanism can frequently be circumvented by adaptive attackers who specifically craft their attacks to evade known protection mechanisms \cite{13,18}. For example, WaNet~\cite{nguyen2021wanet} and ISSBA were proposed to evade detection by Neural Cleanse and Spectral Signatures \cite{13,18}. Scaling attacks can bypass distance-based federated learning aggregation defenses \cite{19}. Similarly, clean-label attacks can bypass defenses that rely on checking or inspecting class labels \cite{16,21}. These findings exemplify the continuous arms race between attackers and defense mechanisms, in which a single defense mechanism may provide only temporary protection. Future research should therefore focus on multi-layered and adaptive defense systems that combine multiple protection techniques and account for increasingly AI-enabled and adaptive adversarial capabilities \cite{Elsayed2026Ransomware}. Examples include the multi-layered framework proposed by Rustam et al. \cite{9} and the MEDLEY ensemble disagreement strategy \cite{11}. These techniques are designed to offer more robust and flexible protection as attack tactics evolve. Explainability represents another promising direction, as interpretable AI-based cybersecurity mechanisms can provide insights into model decision-making \cite{Elsayed2025Xception}. Future research should investigate whether such interpretability mechanisms can support the identification of abnormal learned representations associated with data poisoning.

\subsection{Scalability Limitations}

Most of the defenses discussed in the literature were evaluated on relatively small benchmark datasets, such as MNIST, CIFAR-10, and SpamBase, under controlled poisoning settings \cite{4,14}. However, real-world artificial intelligence systems operate at a much larger scale, making computationally demanding methods such as influence function analysis \cite{5,21}, dual-GAN architectures \cite{14}, and CRFL smoothing \cite{19} difficult to apply in practice. A defense that performs well on a dataset with only 1,000 samples \cite{2}, or even on a wearable dataset with approximately 100,000 samples \cite{10}, may not perform similarly when deployed in large production systems. In the smart grid domain, there is some evidence of real-world testing, with Bhattacharjee et al. \cite{15} evaluating Cauchy-based loss functions using actual metering infrastructure. However, the study identified practical challenges related to the proper calibration of the defense. This demonstrates that there is still a substantial gap between defenses that perform well in experimental settings and those that can be deployed efficiently in real-world artificial intelligence systems. Thus, lightweight and scalable defenses remain an important direction for future research.

\subsection{Absence of Standardized Benchmarks}

There is currently no common evaluation benchmark for data poisoning defenses, making it difficult to compare results across different studies reliably \cite{3,19}. Researchers often use different datasets, poisoning rates, attack settings, and evaluation metrics, meaning that the performance comparisons presented in Table I should be viewed as approximate rather than conclusive. This problem is even more pronounced in federated learning, where studies differ considerably in the number of participating clients, the manner in which data are distributed among them, and the proportion of malicious clients involved \cite{19,22}. Chaalan et al. \cite{23} introduced the DPA Roadmap to provide a more structured approach to selecting and understanding suitable defense methods. While this represents a useful step toward more systematic evaluation, it does not fully address the need for a standardized benchmark that would allow researchers to evaluate and compare data poisoning defenses under consistent conditions.

\subsection{Emerging Threat Surface}

Three areas still receive limited attention with respect to defenses against data poisoning. First, poisoning in LLMs and generative AI creates new challenges that existing defenses are not fully prepared to address. For example, ICLPoison attacks can reduce the accuracy of in-context learning by 10--30\% simply through synonym and character replacements \cite{3}. Supply chain attacks are even more concerning because poisoning a foundation model can affect many downstream institutions that depend on the same model \cite{11}. Existing methods, such as knowledge graph verification, output filtering, and RLHF alignment, provide some protection but do not cover all possible attacks \cite{3,16}. Second, poisoning attacks against code generators can achieve an 80\% attack success rate without affecting the correctness of the generated code \cite{12}. As a result, standard code quality measures may fail to detect that the model has been poisoned. Finally, healthcare AI faces a different challenge, as privacy regulations can restrict institutions from sharing the information needed to identify suspicious patterns across organizations \cite{11}. This creates an important defense gap that cannot be addressed through technical solutions alone.

\section{Conclusion}\label{sec:conclusion}

This paper provides a structured comparison of data poisoning attacks and defenses across 23 studies, including centralized deep learning, federated learning, and domain-specific artificial intelligence systems. The findings indicate that data poisoning represents a serious threat to AI security because it targets the data on which the entire system relies. If the training data are compromised, the reliability of the model can be affected before other security measures have an opportunity to respond.

The comparison of defense methods shows that many solutions have been developed, but important weaknesses remain. Well-known defenses such as Neural Cleanse, Activation Clustering, STRIP, Fine-Pruning, and Byzantine-robust aggregation have demonstrated effectiveness against the attacks they were designed to address. However, attackers can adapt their strategies to evade these defenses. Importantly, no individual defense has been shown to be effective across all attack types, system scales, and attacker capabilities \cite{1,19}. Thus, fully mitigating data poisoning by relying on a single defense mechanism remains challenging.

This review identifies three areas that require greater attention in future research. First, defense frameworks should combine multiple layers of detection, mitigation, and certified robustness rather than relying on a single method. Second, scalability should be considered alongside detection accuracy, as a defense that performs well in a small-scale experiment may not be practical for a large real-world system. Third, standardized benchmarks incorporating different attack methods, poisoning rates, and evaluation conditions are needed to enable fair and consistent comparisons of defense techniques \cite{3,23}.

Ultimately, data integrity should not be considered merely another component of AI security because other protections depend on it. If the data used to train a model are not trustworthy, the security and reliability of the resulting model may also be compromised. Although defenses have improved considerably, there remains a clear gap between protection demonstrated in controlled experiments and protection achievable in real-world artificial intelligence systems. Building trustworthy artificial intelligence systems will therefore require defenses that are more robust, scalable, and capable of adapting to emerging poisoning strategies.

\bibliographystyle{splncs04}
\bibliography{references}

\end{document}